\documentclass[10pt,conference,letterpaper]{IEEEtran}
\IEEEoverridecommandlockouts
\usepackage[utf8]{inputenc}
\usepackage[T1]{fontenc}
\usepackage{cite}
\usepackage[cmex10]{amsmath}
\usepackage{amssymb,graphicx}
\usepackage[hidelinks]{hyperref}

\newtheorem{theorem}{Theorem}
\newtheorem{lemma}{Lemma}
\newtheorem{definition}{Definition}
\newtheorem{assumption}{Assumption}
\newtheorem{remark}{Remark}
\newcommand{\E}{\mathbb E}
\newcommand{\R}{\mathbb R}
\newcommand{\norm}[1]{\lVert #1\rVert}

\begin{document}
\title{Sensor Redundancy Expands the Regulation Region\\
Over a Gaussian Feedback MAC}
\author{\IEEEauthorblockN{Xinming Yu\textsuperscript{1}, Minjie Tang\textsuperscript{2},
Chan Wang\textsuperscript{1}, Ming-min Zhao\textsuperscript{1}, and Songfu Cai\textsuperscript{1}%
\thanks{\textsuperscript{1}College of Information Science and Electronic Engineering,
Zhejiang University, Hangzhou, China
(e-mail: \{yuxinming, 0617464, zmmblack, sfcai\}@zju.edu.cn).}%
\thanks{\textsuperscript{2}Department of Electrical Engineering,
Chalmers University of Technology, Gothenburg, Sweden
(e-mail: minjie@chalmers.se).}}}
\maketitle
\thispagestyle{empty}
\pagestyle{empty}

\begin{abstract}
We study how sensor redundancy affects the regulation
of an $N$-dimensional linear system.
Sensors communicate with a remote controller over a
shared Gaussian multiple-access channel with feedback
under a total transmit power budget $P$.
We show that adding any one sensor to a collectively
observable set strictly expands its regulation region.
For any two collectively observable sensor sets $\mathcal I$
and $\mathcal J$, the ratio of their required transmit
powers approaches $|\mathcal J|/|\mathcal I|$ as the target
root-mean-square (RMS) regulation exponent tends to infinity.
For the same power budget $P$, the difference between
their optimal RMS regulation exponents approaches
$\frac{1}{2N}\log_2(|\mathcal I|/|\mathcal J|)$
bits per slot as $P\to\infty$.
We derive a lower bound on the required transmit power
using mutual information and show that approaching this
bound requires nearly identical channel inputs.
We propose a periodic feedback coding and deadbeat control
scheme that asymptotically achieves this bound even when
the sensors have no observable state component in common.
\end{abstract}


\section{Introduction}\label{sec:introduction}

In networked control systems, controllers use measurements
from spatially distributed sensors for various control tasks,
such as stabilizing industrial batch
reactors~\cite{maass2025power} and regulating frequency in
interconnected power systems~\cite{hu2026balance}.
These tasks require accurate and timely information about
the system state.
Over noisy channels, the accuracy of the controller's state
estimate depends on both the coding scheme and the transmit
power available to the sensors~\cite{han,liufilter}.
Insufficient transmit power can even make stabilization
impossible~\cite{zaidi,liu}.

When several sensors share a total transmit power budget,
a basic design problem is to decide which sensors should
transmit. One natural choice is to allocate the entire
budget to a subset of sensors that jointly make the system
observable. For example, consider three collectively
observable sensors with measurements $y_1(k)$, $y_2(k)$, and
$y_3(k)=y_1(k)+y_2(k)$.
Since any two measurements determine the third, it may
seem sufficient to activate only two sensors.
We show, however, that activating the third sensor strictly
expands the regulation region. With all three sensors,
the controller can even regulate the state at power levels
insufficient for any two sensors.

Sensor selection under a sensing budget has been studied for
Kalman filtering~\cite{zhangKF} and linear quadratic Gaussian
control~\cite{tzoumasLQG}. When sensors communicate over
separate links, the rates required for stabilization depend
on the system dynamics~\cite{nair,tatikonda} and the state
components observed by each sensor~\cite{multirate,johnston}.
For distributed state estimation over Gaussian networks,
Li et al.~\cite{li2026} studied how local observations
affect the decay rate of the mean-square estimation error
at high signal-to-noise ratio. Zafzouf et al.~\cite{zafzouf}
related uniformly bounded state estimation over a
multiple-access channel (MAC) to its zero-error capacity region.

Over a Gaussian MAC, the receiver can exploit
signal superposition for function computation~\cite{nazer,dai}
and source reconstruction~\cite{gastpar,lapidoth,tian}.
Feedback allows the encoders to refine the receiver's estimate
over successive transmissions~\cite{sk,af,han}. For independent
messages, Ozarow~\cite{ozarow} characterized the capacity region
of the two-user Gaussian MAC with feedback in terms of the
input correlation. Linear feedback achieves the sum capacity
in the symmetric multiuser case~\cite{linear,sula}.
These works characterize the communication rates
required for stabilization and the achievable rates over
Gaussian MACs with feedback. However, they do not quantify
how sensor redundancy affects the transmit power required
for regulation or the convergence rate achievable under
a given power budget.

In this paper, we study the regulation of an $N$-dimensional
linear system over a Gaussian MAC with feedback under a total
transmit power budget $P$ per slot. Our main contributions
are summarized as follows.

\begin{itemize}
\item \textbf{Regulation gains from sensor redundancy.}
We show that adding any one sensor to a collectively
observable set strictly expands its regulation region.
For any two collectively observable sets, the
asymptotic power ratio and the gain in the optimal
regulation exponent depend on the two sets only through
their cardinality ratio.

\item \textbf{Information theoretic converse.}
We use mutual information to derive a lower bound on
the required transmit power. We further show that
approaching this bound requires the sensors to transmit
nearly identical signals.

\item \textbf{Asymptotically optimal feedback coding and control.}
We propose a periodic feedback coding and deadbeat control
scheme. By designing the local coding directions and
phase weights, we asymptotically achieve the power lower
bound even when the sensors have no observable state
component in common.
\end{itemize}

\noindent\emph{Notation.}
We use $|\cdot|$ for absolute value or set cardinality,
$\operatorname{col}$ for vertical stacking, and $\ker$ for
the kernel of a matrix.
We use $\norm{\cdot}$ for the Euclidean norm of a vector
and the spectral norm of a matrix.

\section{System Model and Problem Formulation}\label{sec:system_model}

\subsection{System Model and Feedback MAC}

Consider a discrete-time linear system monitored by $M$ sensors
indexed by $\mathcal M\triangleq\{1,\ldots,M\}$.
At time slot $k\ge0$, the system state $\mathbf x(k)\in\R^N$
and the sensor measurements satisfy
\begin{equation}
\mathbf x(k+1)=\alpha\mathbf A\mathbf x(k)+\mathbf B\mathbf u(k),
\quad y_i(k)=\mathbf c_i^\top\mathbf x(k).
\label{eq:plant}
\end{equation}
Here $\alpha\mathbf A\in\R^{N\times N}$ is the state transition
matrix, where $\mathbf A$ is nonsingular and $\alpha>0$ is a
scaling factor. The control input is $\mathbf u(k)\in\R^{n_u}$
and the input matrix is $\mathbf B\in\R^{N\times n_u}$.
The initial state satisfies $\mathbf x(0)\sim\mathcal N(\mathbf 0,\mathbf I_N)$.
For $i\in\mathcal M$, $y_i(k)\in\R$ is sensor $i$'s local state
measurement and $\mathbf c_i\in\R^N\setminus\{\mathbf 0\}$ is
its measurement vector.

The $M$ sensors communicate with a remote controller over a
shared Gaussian MAC with feedback. At each time slot $k$,
sensor $i\in\mathcal M$ transmits an encoded symbol $s_i(k)\in\R$.
The sensors share a total transmit power budget $P\ge0$
per slot. The channel output and transmit powers satisfy
\begin{equation}
z(k)=\sum_{i\in\mathcal M}s_i(k)+v(k),\quad
\sum_{i\in\mathcal M}\E[s_i(k)^2]\le P,
\label{eq:channel}
\end{equation}
where the channel noise samples $v(k)$ are independent and
identically distributed as $\mathcal N(0,1)$ and independent
of $\mathbf x(0)$.
Upon receiving $z(k)$, the controller applies $\mathbf u(k)$
to the system and feeds $z(k)$ back noiselessly to all sensors
before slot $k+1$.

A scheme consists of causal encoders $f_{i,k}$ and control
policies $\pi_k$, which are deterministic, Borel measurable,
and fixed before operation. The channel inputs and control
input are given by
\begin{equation}
s_i(k)=f_{i,k}(\mathbf y_i^k,\mathbf z^{k-1}),\quad
\mathbf u(k)=\pi_k(\mathbf z^k),
\label{eq:policy}
\end{equation}
where $\mathbf y_i^k=(y_i(0),\ldots,y_i(k))^\top$,
$\mathbf z^k=(z(0),\ldots,z(k))^\top$, and $\mathbf z^{-1}$
denotes the empty sequence.

\subsection{Sensor Redundancy and Regulation Region}

A nonempty sensor set $\mathcal I\subseteq\mathcal M$ is
collectively observable if the pair
$(\mathbf A,\operatorname{col}_{i\in\mathcal I}\mathbf c_i^\top)$
is observable.
We make the following assumption on the system and
the full sensor network.

\begin{assumption}\label{ass:plant}
The pair $(\mathbf A,\mathbf B)$ is controllable, and the pair
$(\mathbf A,\operatorname{col}_{i\in\mathcal M}\mathbf c_i^\top)$
is observable.
\end{assumption}

A proper subset of $\mathcal M$ may itself be collectively observable. This motivates the following definition of
sensor redundancy.

\begin{definition}\label{def:redundancy}
For sensor sets $\mathcal J\subsetneq\mathcal I\subseteq\mathcal M$,
the sensors in $\mathcal I\setminus\mathcal J$ are redundant
for observability if $\mathcal J$ is collectively observable.
\end{definition}

To quantify the effect of sensor redundancy, we define
the regulation region of a sensor set as follows.

\begin{definition}\label{def:regulation}
For a fixed sensor set $\mathcal I$, a scheme is admissible
for $(\mathcal I,P)$ if it satisfies~\eqref{eq:channel}
and $s_i(k)=0$ for all $i\notin\mathcal I$ and all $k$.
Let $\zeta\ge0$ denote the target root-mean-square (RMS)
regulation exponent in bits per slot.
For $\zeta=0$, an admissible scheme achieves the target
if it regulates the state in mean square, i.e.,
$\lim_{k\to\infty}\E[\norm{\mathbf x(k)}^2]=0$.
For $\zeta>0$, it achieves the target if there exists
a finite $C_\zeta$ such that
\begin{equation}
\E\big[\norm{\mathbf x(k)}^2+\norm{\mathbf u(k)}^2\big]
\le C_\zeta 2^{-2\zeta k},\quad k\ge0.
\label{eq:rms}
\end{equation}
We define the regulation region $\mathcal R_{\mathcal I}(\alpha)$ as the set of all achievable pairs $(P,\zeta)$.
\end{definition}

We compare the transmit power required by different sensor
sets to achieve the same target $\zeta$ and the RMS regulation
exponents they can achieve under the same power budget $P$.
Specifically, we define
\begin{equation}
\begin{aligned}
P_{\mathcal I}^\star(\alpha,\zeta)
&=\inf\{P:(P,\zeta)\in\mathcal R_{\mathcal I}(\alpha)\},\\
\zeta_{\mathcal I}^\star(\alpha,P)
&=\sup\{\zeta:(P,\zeta)\in\mathcal R_{\mathcal I}(\alpha)\},
\end{aligned}
\label{eq:powerexponent}
\end{equation}
where we take $\inf\emptyset=+\infty$ and $\sup\emptyset=0$.

To focus on the effect of sensor redundancy, we consider
two collectively observable sensor sets $\mathcal I$ and
$\mathcal J$ with $\mathcal J\subsetneq\mathcal I\subseteq\mathcal M$.
Since the sensors in $\mathcal I\setminus\mathcal J$ can
remain silent, any scheme admissible for $(\mathcal J,P)$
is also admissible for $(\mathcal I,P)$. Thus,
\begin{equation}
\mathcal R_{\mathcal J}(\alpha)\subseteq\mathcal R_{\mathcal I}(\alpha).
\label{eq:inclusion}
\end{equation}
We investigate whether activating redundant sensors
makes the inclusion strict and
quantify the resulting regulation gains.

\section{Main Results}\label{sec:main_results}

To compare the regulation regions of different sensor sets,
we first derive an asymptotically tight lower bound on
the required transmit power
$P_{\mathcal I}^\star(\alpha,\zeta)$.

\begin{theorem}[Transmit power requirements]\label{th:main}
Let $\mathcal I$ be a collectively observable sensor set.
Under Assumption~\ref{ass:plant} and~\eqref{eq:channel},
every $(P,\zeta)\in\mathcal R_{\mathcal I}(\alpha)$ satisfies
\begin{equation}
1+|\mathcal I|P\ge|\det(\alpha 2^\zeta\mathbf A)|^2,
\label{eq:regcondition}
\end{equation}
with strict inequality when $\zeta=0$.
A family of periodic feedback codes with deadbeat control
asymptotically achieves the power lower bound
in~\eqref{eq:regcondition}. Thus,
\begin{equation}
\lim_{\alpha 2^\zeta\to\infty}
\frac{P_{\mathcal I}^\star(\alpha,\zeta)}
{|\det(\alpha 2^\zeta\mathbf A)|^2}=\frac1{|\mathcal I|}.
\label{eq:law}
\end{equation}
\end{theorem}
\begin{IEEEproof}
See Section~\ref{sec:proofs}.
\end{IEEEproof}

We next quantify how sensor redundancy
can reduce $P_{\mathcal I}^{\star}(\alpha,\zeta)$ for a given
$\zeta$ and increase $\zeta_{\mathcal I}^{\star}(\alpha,P)$
for a given $P$.

\begin{theorem}[Regulation gains from sensor redundancy]\label{th:gains}
Let $\mathcal I$ and $\mathcal J$ be collectively observable
subsets of $\mathcal M$. Under Assumption~\ref{ass:plant}
and~\eqref{eq:channel}, the following results hold.

\textup{(i)} \textbf{Asymptotic regulation gains.}
We have
\begin{gather}
\lim_{\alpha\to\infty}\frac{P_{\mathcal I}^\star(\alpha,0)}
{P_{\mathcal J}^\star(\alpha,0)}
=\lim_{\zeta\to\infty}\frac{P_{\mathcal I}^\star(\alpha,\zeta)}
{P_{\mathcal J}^\star(\alpha,\zeta)}
=\frac{|\mathcal J|}{|\mathcal I|},
\label{eq:powersaving}\\
\lim_{P\to\infty}\big(\zeta_{\mathcal I}^\star(\alpha,P)
-\zeta_{\mathcal J}^\star(\alpha,P)\big)
=\frac1{2N}\log_2\frac{|\mathcal I|}{|\mathcal J|}.
\label{eq:rate}
\end{gather}

\textup{(ii)} \textbf{Expansion of the regulation region.}
If $\mathcal J\subsetneq\mathcal I$, then for every $\alpha>0$,
\begin{equation}
\mathcal R_{\mathcal J}(\alpha)
\subsetneq\mathcal R_{\mathcal I}(\alpha).
\label{eq:strictexpansion}
\end{equation}
Moreover, fix $1/|\mathcal I|<\eta<1/|\mathcal J|$ and
$0<\zeta<\frac1{2N}\log_2(|\mathcal I|\eta)$.
For all sufficiently large $\alpha$ and every $P$ satisfying
\begin{equation}
\eta\big(|\det(\alpha\mathbf A)|^2-1\big)\le P\le
\frac{|\det(\alpha\mathbf A)|^2-1}{|\mathcal J|},
\label{eq:interval}
\end{equation}
$\mathcal I$ achieves $\zeta$, while $\mathcal J$ cannot
regulate the state in mean square.
\end{theorem}

\begin{IEEEproof}
For part~(i), we apply~\eqref{eq:law} in Theorem~\ref{th:main}
to $\mathcal I$ and $\mathcal J$. Taking ratios gives both
limits in~\eqref{eq:powersaving}.
To derive~\eqref{eq:rate}, we first estimate
$\zeta_{\mathcal I}^\star(\alpha,P)$ for fixed $\alpha$
and large $P$. By~\eqref{eq:law},
$\lim_{\zeta\to\infty}P_{\mathcal I}^\star(\alpha,\zeta)/2^{2N\zeta}
=|\det(\alpha\mathbf A)|^2/|\mathcal I|$.
This suggests approximating $\zeta_{\mathcal I}^\star(\alpha,P)$
by $b(P)=\frac1{2N}\log_2(|\mathcal I|P/|\det(\alpha\mathbf A)|^2)$.
For every $\epsilon>0$, substituting $\zeta=b(P)\pm\epsilon$
into~\eqref{eq:law} gives
\begin{equation}
\lim_{P\to\infty}\frac{P_{\mathcal I}^\star(\alpha,b(P)\pm\epsilon)}P
=2^{\pm2N\epsilon}.
\label{eq:inverse}
\end{equation}
For sufficiently large $P$, $b(P)-\epsilon$ is achievable
under budget $P$, whereas $b(P)+\epsilon$ is not.
By~\eqref{eq:powerexponent},
$b(P)-\epsilon\le\zeta_{\mathcal I}^\star(\alpha,P)\le b(P)+\epsilon$.
Thus $\zeta_{\mathcal I}^\star(\alpha,P)=b(P)+o(1)$.
Repeating the argument for $\mathcal J$ and subtracting
gives~\eqref{eq:rate}.

For part~(ii), suppose $\mathcal J\subsetneq\mathcal I$.
Then $|\mathcal I|>|\mathcal J|$, so the limit in~\eqref{eq:rate}
is positive. Thus for each fixed
$\alpha>0$ and sufficiently large $P$,
$\zeta_{\mathcal I}^\star(\alpha,P)>\zeta_{\mathcal J}^\star(\alpha,P)$.
Together with~\eqref{eq:inclusion}, this proves~\eqref{eq:strictexpansion}.
Moreover, for $\eta$ and $\zeta$ in part~(ii),~\eqref{eq:law} gives
\begin{equation}
\lim_{\alpha\to\infty}
\frac{P_{\mathcal I}^\star(\alpha,\zeta)}{|\det(\alpha\mathbf A)|^2-1}
=\frac{2^{2N\zeta}}{|\mathcal I|}<\eta.
\label{eq:intervalgain}
\end{equation}
Thus, for sufficiently large $\alpha$, a single scheme for
$\mathcal I$ achieves $\zeta$ throughout~\eqref{eq:interval}.
Since $1+|\mathcal J|P\le|\det(\alpha\mathbf A)|^2$ throughout
this interval, $\mathcal J$ cannot regulate the state in mean
square by~\eqref{eq:regcondition}.
\end{IEEEproof}

\begin{remark}
By~\eqref{eq:strictexpansion} in Theorem~\ref{th:gains}(ii),
adding any one sensor to a collectively observable set
strictly expands its regulation region.
Moreover, the asymptotic gains in~\eqref{eq:powersaving}
and~\eqref{eq:rate} depend on $\mathcal I$ and $\mathcal J$
only through $|\mathcal I|/|\mathcal J|$.
Thus, two collectively observable sets of the same size
have the same leading power requirement even if their
sensors observe different state components.
\end{remark}

\section{Proof of Theorem~\ref{th:main}}\label{sec:proofs}

\subsection{Converse}\label{subsec:converse}

We first bound the information the controller obtains about
$\mathbf x(0)$ from the first $k$ channel outputs.
Consider any admissible scheme for $(\mathcal I,P)$ and let
$I(k)=I(\mathbf x(0);\mathbf z^{k-1})$.
For $0\le\tau<k$, $\mathbf x(0)$ and $\mathbf z^{\tau-1}$
determine all channel inputs at time $\tau$ by~\eqref{eq:plant}
and~\eqref{eq:policy}. Since $v(\tau)$ is independent of
$\mathbf x(0)$ and $\mathbf z^{\tau-1}$,
$h(z(\tau)\mid\mathbf x(0),\mathbf z^{\tau-1})=h(v(\tau))$,
where $h(\cdot)$ denotes differential entropy in bits.
Moreover, since sensors outside $\mathcal I$ remain silent,
$\operatorname{Var}(z(\tau))\le 1+\E[(\sum_{i\in\mathcal I}s_i(\tau))^2]$.
By the chain rule for mutual information,
\begin{equation}
\begin{aligned}
I(k)&=\sum_{\tau=0}^{k-1}
\big[h(z(\tau)\mid\mathbf z^{\tau-1})-h(v(\tau))\big]\\
&\le\frac12\sum_{\tau=0}^{k-1}\log_2\Big(1+
\E\Big[\Big(\sum_{i\in\mathcal I}s_i(\tau)\Big)^2\Big]\Big)\\
&\le\frac k2\log_2\Big(1+\frac1k\sum_{\tau=0}^{k-1}
\E\Big[\Big(\sum_{i\in\mathcal I}s_i(\tau)\Big)^2\Big]\Big),
\end{aligned}
\label{eq:channelinfo}
\end{equation}
where the first inequality follows by dropping the conditioning
and applying the Gaussian maximum entropy bound~\cite{cover},
and the second follows from Jensen's inequality.

We next bound the information required for regulation.
For $\E[\norm{\mathbf x(k)}^2]<\infty$, the Gaussian maximum
entropy bound gives
\begin{equation}
h(\mathbf x(k)\mid\mathbf z^{k-1})\le h(\mathbf x(k))
\le\frac N2\log_2\frac{2\pi e\,\E[\norm{\mathbf x(k)}^2]}{N}.
\label{eq:stateentropy}
\end{equation}
Given $\mathbf z^{k-1}$, the past control inputs are known,
so $\mathbf x(k)$ is a translation of $(\alpha\mathbf A)^k\mathbf x(0)$.
Since $\mathbf x(0)$ is standard Gaussian, the entropy
transformation rule and~\eqref{eq:stateentropy} give
\begin{equation}
\begin{aligned}
I(k)&=h(\mathbf x(0))+k\log_2|\det(\alpha\mathbf A)|
-h(\mathbf x(k)\mid\mathbf z^{k-1})\\
&\ge k\log_2|\det(\alpha\mathbf A)|
-\frac N2\log_2\frac{\E[\norm{\mathbf x(k)}^2]}{N}.
\end{aligned}
\label{eq:plantinfo}
\end{equation}

By Cauchy--Schwarz and~\eqref{eq:channel}, the received signal
power satisfies $\E[(\sum_{i\in\mathcal I}s_i(\tau))^2]\le|\mathcal I|P$.
If the scheme regulates the state in mean square, then
$\E[\norm{\mathbf x(k)}^2]<N$ for all sufficiently large $k$.
Thus, by~\eqref{eq:plantinfo} and~\eqref{eq:channelinfo},
$\log_2|\det(\alpha\mathbf A)|<I(k)/k\le\frac12\log_2(1+|\mathcal I|P)$,
proving the strict inequality in~\eqref{eq:regcondition} for $\zeta=0$.

More generally, if the scheme achieves $\zeta\ge0$, then
$\E[\norm{\mathbf x(k)}^2]=O(2^{-2\zeta k})$
by Definition~\ref{def:regulation}. Substituting into~\eqref{eq:plantinfo}
gives $I(k)\ge k\log_2|\det(\alpha 2^\zeta\mathbf A)|-O(1)$.
Combining this bound with~\eqref{eq:channelinfo}, dividing
by $k$, and taking the limit inferior, we obtain
\begin{equation}
|\det(\alpha 2^\zeta\mathbf A)|^2-1
\le\liminf_{k\to\infty}\frac1k\sum_{\tau=0}^{k-1}
\E\Big[\Big(\sum_{i\in\mathcal I}s_i(\tau)\Big)^2\Big]\le|\mathcal I|P.
\label{eq:powerlower}
\end{equation}
Thus~\eqref{eq:regcondition} holds and
$P_{\mathcal I}^\star(\alpha,\zeta)\ge
(|\det(\alpha 2^\zeta\mathbf A)|^2-1)/|\mathcal I|$.
This proves the converse in~\eqref{eq:law}.

The converse bound~\eqref{eq:powerlower} also gives a necessary
condition on the channel inputs of asymptotically optimal schemes.
Consider a family of schemes achieving $\zeta$ with
$\lim_{\alpha 2^\zeta\to\infty}
|\mathcal I|P/|\det(\alpha 2^\zeta\mathbf A)|^2=1$. For each $\tau\ge0$, we have
\begin{equation}
|\mathcal I|\sum_{i\in\mathcal I}s_i(\tau)^2
-\Big(\sum_{i\in\mathcal I}s_i(\tau)\Big)^2
=\frac12\sum_{i,j\in\mathcal I}
(s_i(\tau)-s_j(\tau))^2.
\label{eq:gap}
\end{equation}
We take expectations in~\eqref{eq:gap} and average over the
first $k$ slots. For any $i,j\in\mathcal I$, the power
constraint~\eqref{eq:channel} and~\eqref{eq:powerlower} then give
\begin{multline}
\limsup_{k\to\infty}\frac1k\sum_{\tau=0}^{k-1}
\E\big[(s_i(\tau)-s_j(\tau))^2\big]\\
\le|\mathcal I|P+1-|\det(\alpha 2^\zeta\mathbf A)|^2=o(P).
\label{eq:pairwise}
\end{multline}

Thus, to approach the power lower bound in~\eqref{eq:regcondition}, the sensors
must transmit nearly identical signals in the sense
of~\eqref{eq:pairwise}.

\subsection{Periodic Feedback Coding and Control}\label{subsec:feedback}

We use the following periodic feedback coding and control scheme
to establish achievability in Theorem~\ref{th:main}.
For $0\le k<N$, we set $s_i(k)=0$ and $\mathbf u(k)=\mathbf 0$.
Then $y_i(k)=\alpha^k\mathbf c_i^\top\mathbf A^k\mathbf x(0)$.
Since $\alpha>0$, these $N$ measurements determine the
orthogonal projection of $\mathbf x(0)$ onto the observable
subspace of sensor $i$,
\begin{equation}
\mathcal V_i=\operatorname{span}\{(\mathbf A^\tau)^\top\mathbf c_i:0\le\tau<N\}.
\label{eq:observable}
\end{equation}
By the observability rank criterion, $\mathcal I$ is collectively
observable if and only if $\sum_{i\in\mathcal I}\mathcal V_i=\R^N$.

For ease of analysis, write $\alpha\mathbf A=\bar\alpha\bar{\mathbf A}$,
where $\bar\alpha=\alpha|\det\mathbf A|^{1/N}$ and
$\bar{\mathbf A}=\mathbf A/|\det\mathbf A|^{1/N}$.
For $k\ge N$, let $t=k-N$. Each sensor $i\in\mathcal I$
transmits a scaled prediction error of a locally
observable component of $\mathbf x(0)$, given by
\begin{equation}
s_i(k)=g_t\mathbf d_{i,\phi}^\top\bar{\mathbf A}^t
\big(\mathbf x(0)-\E[\mathbf x(0)\mid\mathbf z^{k-1}]\big).
\label{eq:send}
\end{equation}
Here $\phi=t\bmod T$ denotes the phase, where $T$ is the coding period, 
and $\mathbf d_{i,\phi}\in\mathcal V_i$ is the local coding direction.
For a target exponent $\zeta>0$, the encoding gain is
$g_t=\kappa w_\phi r^t$, where $\kappa>0$ is a scaling
constant, $w_\phi>0$ is a common phase weight for $\mathcal I$,
and $r=\bar\alpha 2^\zeta$ is the geometric growth factor.
Thus, $r^{2N}=|\det(\alpha 2^\zeta\mathbf A)|^2$.
By Cayley--Hamilton, $\mathcal V_i$ is $\mathbf A^\top$-invariant.
Hence $(\bar{\mathbf A}^t)^\top\mathbf d_{i,\phi}\in\mathcal V_i$,
and sensor $i$ can compute
$\mathbf d_{i,\phi}^\top\bar{\mathbf A}^t\mathbf x(0)$
from $\mathbf y_i^{N-1}$.

After receiving $z(k)$, the controller recovers the noisy aggregated measurements by computing
\begin{equation}
\widetilde z(k)=z(k)+g_t\mathbf d_\phi^\top\bar{\mathbf A}^t
\E[\mathbf x(0)\mid\mathbf z^{k-1}]=g_t\mathbf d_\phi^\top\bar{\mathbf A}^t\mathbf x(0)+v(k),
\label{eq:aggregate}
\end{equation}
where $\mathbf d_\phi=\sum_{i\in\mathcal I}\mathbf d_{i,\phi}$.
The controller applies the control input
$\mathbf u(k)=\mathbf K\widehat{\mathbf x}(k)$, where
$\widehat{\mathbf x}(k)=\E[\mathbf x(k)\mid\mathbf z^k]$.
By controllability, we choose $\mathbf K$ such that
$\mathbf A_c=\alpha\mathbf A+\mathbf B\mathbf K$
satisfies $\mathbf A_c^N=\mathbf 0$.
The control law also gives zero input for $k<N$ since the
sensors remain silent and $\mathbf x(0)$ has zero mean.
The controller then feeds $z(k)$ back to all sensors.
Each sensor can thus compute $\widetilde z(k)$
using~\eqref{eq:aggregate} and update the conditional
mean in~\eqref{eq:send} by Gaussian conditioning,
starting from $\E[\mathbf x(0)\mid\mathbf z^{N-1}]=\mathbf 0$.

To bound both the state estimation error and the transmit
power, we predict $g_t\bar{\mathbf A}^t\mathbf x(0)$ from
the preceding $N$ observations for $k\ge2N$.
Rescaling the observation
at $k-\ell$ in~\eqref{eq:aggregate} gives, for $1\le\ell\le N$,
\begin{equation}
\frac{g_t}{g_{t-\ell}}\widetilde z(k-\ell)
=\mathbf d_{\phi-\ell}^\top\bar{\mathbf A}^{-\ell}
(g_t\bar{\mathbf A}^t\mathbf x(0))
+\frac{g_t}{g_{t-\ell}}v(k-\ell).
\label{eq:rescaledobservation}
\end{equation}
Here and below, phase indices such as $\phi-\ell$
are taken modulo $T$. Define the observation
matrix $\mathbf M_\phi\in\R^{N\times N}$ and the dual basis of its columns by
\begin{equation}
\mathbf M_\phi=[(\bar{\mathbf A}^{-\ell})^\top
\mathbf d_{\phi-\ell}]_{\ell=1}^N,\quad
\widetilde{\mathbf m}_{\ell,\phi}=\mathbf M_\phi^{-\top}\mathbf e_\ell,
\label{eq:window}
\end{equation}
where $\mathbf e_\ell$ is the $\ell$th coordinate vector.
We choose $\mathbf d_{i,\phi}$ so that each $\mathbf M_\phi$ is nonsingular.
Since $\mathbf M_\phi^{-\top}\mathbf M_\phi^\top=\mathbf I_N$,
multiplying~\eqref{eq:rescaledobservation} by
$\widetilde{\mathbf m}_{\ell,\phi}$ and summing over $\ell$ gives
\begin{equation}
\begin{aligned}
\sum_{\ell=1}^N\frac{g_t}{g_{t-\ell}}\widetilde{\mathbf m}_{\ell,\phi}
\widetilde z(k-\ell)
&=g_t\bar{\mathbf A}^t\mathbf x(0)+\sum_{\ell=1}^N\frac{g_t}{g_{t-\ell}}
\widetilde{\mathbf m}_{\ell,\phi}v(k-\ell).
\end{aligned}
\label{eq:reconstruction}
\end{equation}
Iterating~\eqref{eq:plant} shows that
$\mathbf x(k)-(\alpha\mathbf A)^k\mathbf x(0)$
is determined by the past control inputs.
Thus, to bound the state estimation error, it suffices
to predict $(\alpha\mathbf A)^k\mathbf x(0)$.
Multiplying~\eqref{eq:reconstruction}
by $(\alpha\mathbf A)^N\bar\alpha^t/g_t$ gives such a predictor.
Since $g_t/g_{t-\ell}=r^\ell w_\phi/w_{\phi-\ell}$ and there
are finitely many phases, the noise term in~\eqref{eq:reconstruction}
has bounded second moment. By the optimality of the conditional
mean, the RMS error of $\widehat{\mathbf x}(k)$ is
$O((\bar\alpha/r)^k)=O(2^{-\zeta k})$ for $k\ge2N$.

Iterating~\eqref{eq:plant} and using $\mathbf A_c^N=\mathbf 0$
gives, for $k\ge N$,
\begin{equation}
\mathbf x(k)=-\sum_{\ell=1}^N\mathbf A_c^{\ell-1}\mathbf B\mathbf K
\big(\mathbf x(k-\ell)-\widehat{\mathbf x}(k-\ell)\big).
\label{eq:deadbeat}
\end{equation}
For $k\ge3N$, all the errors in~\eqref{eq:deadbeat} correspond
to $k-\ell\ge2N$. Hence both $\mathbf x(k)$ and $\mathbf u(k)$
have RMS norm $O(2^{-\zeta k})$. All earlier second moments
are finite by~\eqref{eq:plant} and the mean-square contraction
of conditional expectation. Thus, \eqref{eq:rms} holds.

It remains to bound the total transmit power.
For each sensor $i\in\mathcal I$, we construct
a predictor of $g_t\mathbf d_{i,\phi}^\top\bar{\mathbf A}^t\mathbf x(0)$
based on $\mathbf z^{k-1}$ by left-multiplying
\eqref{eq:reconstruction} by $\mathbf d_{i,\phi}^\top$.
By~\eqref{eq:send}, $\E[s_i(k)^2]$ is the minimum
mean-square prediction error among all predictors
based on $\mathbf z^{k-1}$. Since the noise samples are
independent, we obtain
\begin{equation}
\E[s_i(k)^2]\le\sum_{\ell=1}^N r^{2\ell}
\Big(\frac{w_\phi}{w_{\phi-\ell}}\Big)^2
|\widetilde{\mathbf m}_{\ell,\phi}^\top\mathbf d_{i,\phi}|^2.
\label{eq:cov}
\end{equation}
Summing~\eqref{eq:cov} over $i\in\mathcal I$ and taking
the maximum over $\phi$, we obtain the following transmit power upper
bound for $k\ge2N$,
\begin{equation}
P_{\mathcal C}(r)=\max_\phi\sum_{\ell=1}^N r^{2\ell}
\Big(\frac{w_\phi}{w_{\phi-\ell}}\Big)^2
\sum_{i\in\mathcal I}|\widetilde{\mathbf m}_{\ell,\phi}^\top\mathbf d_{i,\phi}|^2,
\label{eq:power}
\end{equation}
where $\mathcal C\triangleq(T,\{\mathbf d_{i,\phi}\},\{w_\phi\})$
denotes the periodic code.
For $N\le k<2N$, the law of total variance gives
$\E[s_i(k)^2]\le g_t^2\norm{(\bar{\mathbf A}^t)^\top\mathbf d_{i,\phi}}^2$.
Thus, by choosing $\kappa$ sufficiently small, the proposed
scheme achieves $\zeta$ under the total transmit power
budget $P_{\mathcal C}(r)$.

\subsection{Design of Local Coding Directions}\label{subsec:alignment}

By~\eqref{eq:regcondition} in Theorem~\ref{th:main},
$P_{\mathcal C}(r)\ge(r^{2N}-1)/|\mathcal I|$.
To approach this bound for large $r$, we consider the
$\ell=N$ term in~\eqref{eq:power}. In phase $\phi$, the
coefficient of $r^{2N}$ can be written as
\begin{equation}
\Big(\frac{w_\phi}{w_{\phi-N}}\Big)^2
\sum_{i\in\mathcal I}|\widetilde{\mathbf m}_{N,\phi}^\top\mathbf d_{i,\phi}|^2
=c_\phi\Big(\frac{w_\phi\Delta_{\phi+1}}
{w_{\phi-N}\Delta_\phi}\Big)^2,
\label{eq:leading}
\end{equation}
where $\Delta_\phi\triangleq|\det\mathbf M_\phi|$. We define
the normalized power coefficient and its geometric mean by
\begin{equation}
c_\phi\triangleq\Big(\frac{\Delta_\phi}{\Delta_{\phi+1}}\Big)^2
\sum_{i\in\mathcal I}|\widetilde{\mathbf m}_{N,\phi}^\top\mathbf d_{i,\phi}|^2,\quad
\bar c=\Big(\prod_{\phi=0}^{T-1}c_\phi\Big)^{1/T}.
\label{eq:loss}
\end{equation}
Since $\prod_{\phi=0}^{T-1}(w_\phi/w_{\phi-N})
=\prod_{\phi=0}^{T-1}(\Delta_{\phi+1}/\Delta_\phi)=1$,
the geometric mean of the coefficients in~\eqref{eq:leading}
is $\bar c$. Thus, by~\eqref{eq:power},
\begin{equation}
\frac{P_{\mathcal C}(r)}{r^{2N}}
\ge\max_\phi c_\phi\Big(\frac{w_\phi\Delta_{\phi+1}}
{w_{\phi-N}\Delta_\phi}\Big)^2\ge\bar c.
\label{eq:peakcoefficient}
\end{equation}

To see how the local coding directions affect $c_\phi$,
define $\mathbf M_{N-1,\phi}\in\R^{N\times(N-1)}$
and choose a vector $\mathbf n_\phi$ such that
\begin{equation}
\mathbf M_{N-1,\phi}\triangleq
[(\bar{\mathbf A}^{-\ell})^\top\mathbf d_{\phi-\ell}]_{\ell=1}^{N-1},
\;\mathbf M_{N-1,\phi}^\top\mathbf n_\phi=\mathbf 0,\;
\norm{\mathbf n_\phi}=1.
\label{eq:normal}
\end{equation}
By~\eqref{eq:window}, $\bar{\mathbf A}^\top\mathbf M_{\phi+1}
=[\mathbf d_\phi,\mathbf M_{N-1,\phi}]$. Thus
$\mathbf M_\phi^{-1}\bar{\mathbf A}^\top\mathbf M_{\phi+1}
=[\mathbf M_\phi^{-1}\mathbf d_\phi,\mathbf e_1,\ldots,\mathbf e_{N-1}]$.
Expanding the determinant along the last row and using
$|\det\bar{\mathbf A}|=1$ gives
\begin{equation}
|\widetilde{\mathbf m}_{N,\phi}^\top\mathbf d_\phi|
=|\det(\mathbf M_\phi^{-1}\bar{\mathbf A}^\top\mathbf M_{\phi+1})|
=\frac{\Delta_{\phi+1}}{\Delta_\phi}.
\label{eq:detratio}
\end{equation}
By~\eqref{eq:window} and~\eqref{eq:normal},
$\ker(\mathbf M_{N-1,\phi}^\top)
=\operatorname{span}\{\widetilde{\mathbf m}_{N,\phi}\}
=\operatorname{span}\{\mathbf n_\phi\}$.
Hence $\Delta_{\phi+1}>0\iff\mathbf n_\phi^\top\mathbf d_\phi\ne0$.
By~\eqref{eq:loss}, \eqref{eq:detratio}, and Cauchy--Schwarz,
\begin{equation}
c_\phi=\frac{\sum_{i\in\mathcal I}
|\mathbf n_\phi^\top\mathbf d_{i,\phi}|^2}
{|\mathbf n_\phi^\top\mathbf d_\phi|^2}
\ge\frac1{|\mathcal I|}.
\label{eq:normalpower}
\end{equation}

Applying the identity in~\eqref{eq:gap} to the normal components
$\mathbf n_\phi^\top\mathbf d_{i,\phi}$ gives
\begin{equation}
c_\phi-\frac1{|\mathcal I|}
=\frac{\sum_{i,j\in\mathcal I}
|\mathbf n_\phi^\top(\mathbf d_{i,\phi}-\mathbf d_{j,\phi})|^2}
{2|\mathcal I|\,|\mathbf n_\phi^\top\mathbf d_\phi|^2}.
\label{eq:projectiongap}
\end{equation}
Thus $c_\phi=1/|\mathcal I|$ if and only if the local coding
directions have the same projection onto $\mathbf n_\phi$.
To relate this condition to~\eqref{eq:pairwise}, consider
the bound on $\E[(s_i(k)-s_j(k))^2]$ derived as in~\eqref{eq:cov}.
Even if $\mathbf d_{i,\phi}\ne\mathbf d_{j,\phi}$, equal projections
imply $\widetilde{\mathbf m}_{N,\phi}^\top
(\mathbf d_{i,\phi}-\mathbf d_{j,\phi})=0$, eliminating the
$r^{2N}$ term in this bound for phase $\phi$.
Since $\mathbf d_\phi$ enters the next $N$ observation
matrices in~\eqref{eq:window}, we design the local coding
directions jointly across phases.

\begin{lemma}[Local coding directions]\label{lem:directions}
For every collectively observable set $\mathcal I$ and
$\epsilon>0$, there exist a period $T$ coprime to $N$ and
local directions $\mathbf d_{i,\phi}\in\mathcal V_i$ such that
every $\mathbf M_\phi$ is nonsingular and 
\begin{equation}
\frac1{|\mathcal I|}\le\bar c
<\frac1{|\mathcal I|}+\epsilon.
\label{eq:coefficientbound}
\end{equation}
\end{lemma}
\begin{IEEEproof}
The lower bound in~\eqref{eq:coefficientbound} follows
from~\eqref{eq:normalpower}. For $N=1$, taking $T=1$ and
$\mathbf d_{i,0}=1/|\mathcal I|$ gives $\Delta_0=1$ and
$\bar c=1/|\mathcal I|$.
For $N\ge2$, let $T>2N$ be coprime to $N$.
By nearly equalizing $\mathbf n_\phi^\top\mathbf d_{i,\phi}$ for each $N\le\phi<T-N$, we show that
for sufficiently large $T$,
$\bar c\le T^{-1}\sum_{\phi=0}^{T-1}c_\phi<1/|\mathcal I|+\epsilon$.

For $\phi<N$ or $\phi\ge T-N$, draw $\mathbf d_\phi$
independently from $\mathcal N(\mathbf 0,\mathbf I_N)$.
Set $\mathbf d_{i,\phi}=\mathbf T_i\mathbf d_\phi$, where
$\mathbf T_i=\mathbf P_i(\sum_{j\in\mathcal I}\mathbf P_j)^{-1}$ and $\mathbf P_i$ denotes the orthogonal projector onto
$\mathcal V_i$.
By collective observability,
$\ker(\sum_i\mathbf P_i)=\bigcap_i\mathcal V_i^\perp=\{\mathbf 0\}$.
Hence $\mathbf T_i$ is well defined,
$\mathbf d_{i,\phi}\in\mathcal V_i$, and
$\sum_i\mathbf T_i=\mathbf I_N$.
The first $N$ directions initialize the recursion. The last $N$
ensure that every observation window crossing the period
boundary contains only independent Gaussian directions.

For $N\le\phi<T-N$, set
\begin{equation}
\mathbf d_{i,\phi}=
\frac{\mathbf P_i\mathbf n_\phi}{|\mathcal I|\,\norm{\mathbf P_i\mathbf n_\phi}^2}
+\mathbf T_i\mathbf p_\phi,
\label{eq:interior}
\end{equation}
where the perturbations $\mathbf p_\phi\in\R^N$ are drawn
uniformly from a common open ball centered at zero with
radius $\min\{1/2,\sqrt{\epsilon/(8\sum_i\norm{\mathbf T_i}^2)}\}$.
The perturbations and the $2N$ Gaussian directions are
mutually independent.

To show that~\eqref{eq:interior} is well defined almost
surely, suppose inductively that
$\mathbf d_0,\ldots,\mathbf d_{\phi-1}$ have a joint density.
The columns of $\mathbf M_\phi$ are invertible linear transforms
of $N$ distinct preceding directions, so they also have a joint
density. Thus $\mathbf M_\phi$ is nonsingular almost surely.
For every $\phi$, we choose $\mathbf n_\phi$ with its
first nonzero entry positive.
Since $\mathbf c_i\ne\mathbf 0$,
$\det[\mathbf M_{N-1,\phi},\mathbf c_i]$ is a nonzero
polynomial and hence vanishes with probability zero.
Thus $\mathbf c_i$ lies outside the column space of
$\mathbf M_{N-1,\phi}$ almost surely, so
$\mathbf n_\phi^\top\mathbf c_i\ne0$.
As $\mathbf c_i\in\mathcal V_i$, this gives
$\mathbf P_i\mathbf n_\phi\ne\mathbf 0$.

Since $\mathbf n_\phi^\top\mathbf P_i\mathbf n_\phi
=\norm{\mathbf P_i\mathbf n_\phi}^2$ and
$\sum_i\mathbf T_i=\mathbf I_N$, we have
\begin{equation}
\mathbf n_\phi^\top\mathbf d_{i,\phi}
=\frac1{|\mathcal I|}+\mathbf n_\phi^\top\mathbf T_i\mathbf p_\phi,
\;\mathbf n_\phi^\top\mathbf d_\phi=1+\mathbf n_\phi^\top\mathbf p_\phi.
\label{eq:normalcomponents}
\end{equation}
The common term $1/|\mathcal I|$ in~\eqref{eq:normalcomponents}
cancels in the differences in~\eqref{eq:projectiongap}.
Since $\norm{\mathbf p_\phi}<1/2$, we have $\mathbf n_\phi^\top\mathbf d_\phi>1/2$.
Thus, applying~\eqref{eq:gap} to $\mathbf n_\phi^\top\mathbf T_i\mathbf p_\phi$ gives
\begin{equation}
0\le c_\phi-\frac1{|\mathcal I|}
\le\frac{\sum_i|\mathbf n_\phi^\top\mathbf T_i\mathbf p_\phi|^2}
{|1+\mathbf n_\phi^\top\mathbf p_\phi|^2}
\le4\norm{\mathbf p_\phi}^2\sum_i\norm{\mathbf T_i}^2<\frac{\epsilon}{2}.
\label{eq:perturbation}
\end{equation}

Since $\sum_i\mathbf T_i\mathbf p_\phi=\mathbf p_\phi$, the conditional
distribution of $\mathbf d_\phi$ given the preceding directions
is uniform on a translate of the ball from which $\mathbf p_\phi$
is drawn. Thus
$\mathbf d_0,\ldots,\mathbf d_\phi$ have a joint density.
Since the recursion uses only the first $N$ Gaussian directions
and the perturbations, $\mathbf d_0,\ldots,\mathbf d_{T-N-1}$
are independent of the last $N$ Gaussian directions.
Hence $\mathbf d_0,\ldots,\mathbf d_{T-1}$ have a joint density.
Every cyclic window uses $N$ distinct
directions, so all $\mathbf M_\phi$ are nonsingular almost surely.

It remains to bound $c_\phi$ in the first and last $N$ phases.
For $\phi<N$, $\mathbf n_\phi$ depends only on other Gaussian
draws at the two ends of the period. For $\phi\ge T-N$, it
depends only on $\mathbf d_0,\ldots,\mathbf d_{\phi-1}$. Thus $\mathbf d_\phi$
is independent of $\mathbf n_\phi$ in all $2N$ phases.
Since $\mathbf d_{i,\phi}=\mathbf T_i\mathbf d_\phi$,
\eqref{eq:normalpower} gives
\begin{equation}
c_\phi\le\Big(\sum_i\norm{\mathbf T_i}^2\Big)
\frac{\norm{\mathbf d_\phi}^2}{|\mathbf n_\phi^\top\mathbf d_\phi|^2}.
\label{eq:boundary}
\end{equation}
The right side is finite almost surely and, by rotational
invariance, has the same distribution for all $T$.
We can thus choose $C$ independently of $T$ so that
$\Pr(c_\phi>C)<1/(4N)$ for each of these $2N$ phases.
By the union bound, $c_\phi\le C$ in all $2N$ phases with
probability at least $1/2$. Combining this bound with~\eqref{eq:perturbation}, we have
\begin{equation}
\bar c\le\frac1T\sum_{\phi=0}^{T-1}c_\phi
\le\frac{T-2N}{T}\Big(\frac1{|\mathcal I|}+\frac\epsilon2\Big)+\frac{2NC}{T}.
\label{eq:phaseaverage}
\end{equation}
Choosing $T>4NC/\epsilon$ gives $2NC/T<\epsilon/2$.
Thus, with positive probability,
every $\mathbf M_\phi$ is nonsingular and~\eqref{eq:coefficientbound}
holds. We fix one such realization before transmission.
\end{IEEEproof}

\subsection{Design of Phase Weights}\label{subsec:proofmain}

To approach the lower bound $\bar c$ in~\eqref{eq:peakcoefficient},
we equalize the coefficients of $r^{2N}$ across phases.
For each $\epsilon>0$, we choose $T$ and the local coding
directions from Lemma~\ref{lem:directions} independently of $r$
so that $\bar c<1/|\mathcal I|+\epsilon$. We set
\begin{equation}
\frac{w_\phi}{w_{\phi-N}}=
\sqrt{\frac{\bar c}{c_\phi}}\frac{\Delta_\phi}{\Delta_{\phi+1}}.
\label{eq:weightratio}
\end{equation}
We have $\prod_{\phi=0}^{T-1}
(\sqrt{\bar c/c_\phi}\,\Delta_\phi/\Delta_{\phi+1})=1$
by~\eqref{eq:loss} and the periodicity of $\Delta_\phi$.
Since $\gcd(T,N)=1$, the ratios determine all the weights
consistently from $w_0=1$.
With~\eqref{eq:weightratio}, the coefficient in~\eqref{eq:leading}
equals $\bar c$ in every phase.
The remaining terms in~\eqref{eq:power} have degree at most
$2N-2$ in $r$. Taking the maximum over the $T$ phases gives
\begin{equation}
P_{\mathcal C}(r)=\bar c r^{2N}+O_{\mathcal C}(r^{2N-2}).
\label{eq:asym}
\end{equation}

By Section~\ref{subsec:feedback}, the scheme achieves $\zeta>0$
with power budget $P_{\mathcal C}(r)$ for $r=\bar\alpha 2^\zeta$.
Combining~\eqref{eq:powerlower} and~\eqref{eq:asym} gives,
for all sufficiently large $r$,
\begin{equation}
\frac{1-r^{-2N}}{|\mathcal I|}\le
\frac{P_{\mathcal I}^\star(\alpha,\zeta)}{r^{2N}}
\le\frac{P_{\mathcal C}(r)}{r^{2N}}<\frac1{|\mathcal I|}+2\epsilon.
\label{eq:sandwich}
\end{equation}
Letting $r\to\infty$ and then $\epsilon\to0$
proves~\eqref{eq:law} for $\zeta>0$.
By letting $\epsilon$ decrease to zero sufficiently slowly
as $r\to\infty$, we obtain a family of codes satisfying
$\lim_{r\to\infty}P_{\mathcal C}(r)/P_{\mathcal I}^\star(\alpha,\zeta)=1$.

For $\zeta=0$, we set $r=\bar\alpha 2^{1/\alpha}$.
The resulting scheme achieves the exponent $1/\alpha>0$
and hence regulates the state in mean square.
By~\eqref{eq:regcondition} in Theorem~\ref{th:main}
and~\eqref{eq:rms}, we have
\begin{equation}
\frac{\bar\alpha^{2N}-1}{|\mathcal I|}\le P_{\mathcal I}^\star(\alpha,0)
\le P_{\mathcal I}^\star(\alpha,1/\alpha)\le P_{\mathcal C}(r).
\label{eq:regpowerlower}
\end{equation}
Since $\lim_{\alpha\to\infty}2^{1/\alpha}=1$,
\eqref{eq:regpowerlower} and the result for $\zeta>0$ give
\begin{equation}
\lim_{\alpha\to\infty}\frac{P_{\mathcal I}^\star(\alpha,0)}{\bar\alpha^{2N}}
=\lim_{\alpha\to\infty}\frac{P_{\mathcal C}(\bar\alpha 2^{1/\alpha})}{\bar\alpha^{2N}}
=\frac1{|\mathcal I|}.
\label{eq:regpowerlimit}
\end{equation}
This completes the proof of Theorem~\ref{th:main}.

\section{Numerical Example}\label{sec:example}

Consider a system of dimension $N=4$ monitored by $M=3$ sensors,
with
\begin{equation}
\alpha\mathbf A=\begin{bmatrix}
1&1&1&1\\
-3&-1&-3&1\\
-1&1&3&1\\
-3&-1&-1&-3
\end{bmatrix},\quad
\mathbf B=(0,1,1,1)^\top.
\label{eq:exampleplant}
\end{equation}
The sensor measurements satisfy
\begin{equation}
\begin{gathered}
y_1(k)=x_1(k)+x_3(k), \quad y_2(k)=-x_1(k)+x_4(k),\\
y_3(k)=y_1(k)+y_2(k)=x_3(k)+x_4(k),
\end{gathered}
\label{eq:examplemeasurements}
\end{equation}
where $x_i(k)$ denotes the $i$th component of $\mathbf x(k)$.
Any two sensors form a collectively observable set $\mathcal J$.
Since $(\mathbf A,\mathbf B)$ is controllable,
Assumption~\ref{ass:plant} holds.

For $\zeta>0$, we use the scheme in Section~\ref{subsec:feedback}
with $T=1$, $w_0=1$, $\kappa=1/4$, and $r=24^{1/4}2^\zeta$.
For the full network, we set
\begin{equation}
\begin{bmatrix}
\mathbf d_{1,0}^\top\\
\mathbf d_{2,0}^\top\\
\mathbf d_{3,0}^\top
\end{bmatrix}
=\frac12\begin{bmatrix}
0&0&1&0\\
2&0&0&1\\
0&0&5&5
\end{bmatrix}.
\label{eq:exampledirections}
\end{equation}
These directions give a nonsingular $\mathbf M_0$ and $c_0=1/3$
even though $\bigcap_{i\in\mathcal M}\mathcal V_i=\{\mathbf 0\}$.
For each sensor pair $\mathcal J$, we normalize the
corresponding coding directions in~\eqref{eq:exampledirections}
to unit length.
We choose $\mathbf K=(2,0,-2/5,2/5)$ so that
$(\alpha\mathbf A+\mathbf B\mathbf K)^4=\mathbf 0$.
With these parameters, the power bound~\eqref{eq:power}
holds in every slot.

\begin{figure}[t]
\centering
\includegraphics[width=0.8\columnwidth]{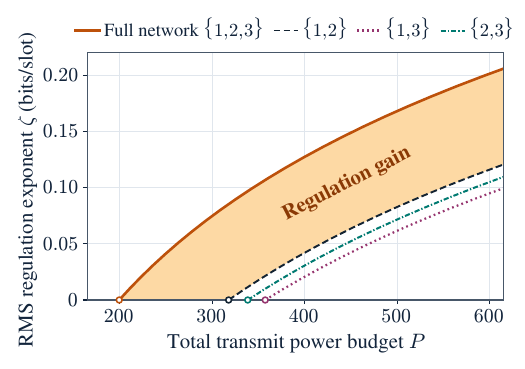}
\caption{Achievable RMS regulation exponents for the full network
and all three sensor pairs.}
\label{fig:region}
\end{figure}

Fig.~\ref{fig:region} plots the achievable exponents obtained
from~\eqref{eq:power}. The orange region shows the gain of
the full network over $\{1,2\}$, the best sensor pair for
the chosen codes.
Throughout $200\le P\le287.5$, the full network achieves
$\zeta>0$, while~\eqref{eq:regcondition} in Theorem~\ref{th:main}
implies that no two sensors can regulate the state in mean square.
For a higher target exponent $\zeta=2$, adding the third
sensor saves at least $33.31\%$ in transmit power.
At the corresponding budget $P=P_{\mathcal C}(r)$,
the exponent gain is at least $0.07307$ bits per slot.
These bounds are close to the asymptotic gains of $1/3$
and $0.07312$ bits per slot predicted by Theorem~\ref{th:gains}(i).

\section{Conclusion}\label{sec:conclusion}
We studied how sensor redundancy affects regulation
over a Gaussian MAC with feedback.
We showed that adding any one sensor to a collectively
observable set strictly expands its regulation region.
As $\zeta\to\infty$, the leading term of
$P_{\mathcal I}^\star(\alpha,\zeta)$ is inversely
proportional to $|\mathcal I|$.
We derived a power lower bound using mutual information
and proposed a periodic feedback coding and deadbeat
control scheme that asymptotically achieves this bound.
Future work will investigate how sensor redundancy affects
the tradeoff between transmit power and steady-state
mean-square regulation error in the presence of process noise.

\clearpage
\section*{Acknowledgment}
DeepSeek was used to improve the language and readability of the
manuscript.

\bibliographystyle{IEEEtran}
\bibliography{ref}
\end{document}